# Beyond the single water dipole: multiple dipolar states in a superatomic surrogate with inverted polarity

Siyuan Li[1], Siyang Liu[1], Zhen Gong[1], Baiqiang Liu[1] & Zhigang Wang[1,2*]

[1] Key Laboratory of Material Simulation Methods & Software of Ministry of Education, College of Physics, Jilin University, Changchun 130012, China.

[2] Institute of Theoretical Chemistry, College of Chemistry, Jilin University, Changchun 130023, China.

[*]e-mail: wangzg@jlu.edu.cn (Z. W.)

## Abstract

Water is a prototypical polar molecule whose permanent dipole reflects its bent geometry and atom-centered valence electronic structure. Whether an oxygen-like configuration within a delocalized valence shell preserves water-like polarity remains unclear. Here we show computationally that substituting the superatom $Mg@Al_{12}$ for oxygen yields a water surrogate, $H_2[Mg@Al_{12}]$, whose closed-shell hydrogen-coordination isomers span dipoles from 0.19 to 1.89 debye (D), including a $C_{2v}$ isomer of comparable magnitude but inverted polarity. Whereas charge separation and polarization reinforce each other in water, they compete across all isomers as the delocalized shell polarizes collectively. Additive single-site shell responses capture the main trends, while non-additive coupling governs orientation and sign near cancellation. Upon dimerization, Al–Al contacts and Al–H–Al bridges replace O–H⋯O hydrogen bonds, redshifting donor Al–H stretches and reorienting pair dipoles across 1.32–4.18 D. Superatomic substitution thus turns local coordination into a collective lever over molecular polarity.

# Main

For molecules with a well-defined central atom, symmetry constrains dipole orientation and the local valence electronic structure governs bond charge separation, providing an atom-centered picture of polarity. Water is the classic example. Its bent $C_{2v}$ geometry and asymmetric charge distribution give rise to a gas-phase dipole moment of 1.855 D [1] that shapes its spectroscopy and intermolecular interactions [2-7]. The total electron density and nuclear positions uniquely determine the molecular dipole, although its decomposition into bond or fragment contributions depends on the chosen partition. For water, the vector sum of its two equivalent O–H bond dipoles captures this polarity along the angle bisector.

That atom-centered picture assumes the valence shell belongs to one atom. Superatoms remove this premise by preserving atom-like electronic shells delocalized across multiple atoms [8-12]. Since atom-like electron shell structure was identified in superatoms, they have been regarded as building blocks able to emulate, and in some cases replace, atoms of the natural elements. Superatomic substitution extends this repertoire beyond individual elements of the periodic table, introducing size, composition and geometry as tunable variables [13-19]. Quasi-chalcogen units, for example, emulate selected properties of oxygen-group elements [19,20]. Superatoms can also serve as building blocks for molecular assemblies and crystalline materials [15,17,21-23]. Crucially for polarity, replacing a central atom with a superatom introduces a spatially extended valence shell that can polarize collectively under local coordination. When a delocalized shell substitutes for a p-block atom, does molecular polarity remain governed by local bond charge separation, or is it reshaped by collective shell polarization?

Water provides a well-defined reference for this question: its bent geometry, polar O–H bonds and oxygen lone pairs are all anchored on a single central atom, giving rise to a single permanent dipole. Replacing oxygen with a superatom turns this question into a direct test. A suitable superatomic substitute must meet a twofold criterion. First, it must supply a lone-pair analogue, as provided by a $2P^4$ frontier configuration. Second, this frontier manifold must extend over a polarizable, delocalized cage, allowing collective shell polarization to compete with local charge separation in determining the molecular dipole. Previous studies have identified a $2P^4$ frontier configuration and a triplet ground state for neutral endohedral $Mg@Al_{12}$ [24], matching atomic oxygen in valence p-shell occupation and spin multiplicity. Its 2P shell extends over the $Al_{12}$ cage and contains a doubly occupied axial $2P_z$ superatomic molecular orbital (SAMO) that serves as the lone-pair analogue. We therefore construct $H_2[Mg@Al_{12}]$, a hydride of the parent superatom, as a superatomic surrogate for water, and place the two hydrogens at distinct coordination sites on the same shell. Varying local coordination on a fixed shell then allows calculations to test directly when local charge separation dictates the dipole and when collective shell polarization takes over.

# Results and discussion

## Hydrogen coordination and the limits of dipole additivity

Replacing oxygen in water with the $Mg@Al_{12}$ superatom introduces multiple hydrogen coordination sites. Geometry optimization and vibrational frequency analysis identify four local minima of $H_2[Mg@Al_{12}]$ with top, bridge or mixed top-bridge coordination, all sharing a 40-electron closed shell (Fig. 1a). Hydrogen atoms initially placed at threefold hollow sites relax to top or bridge sites. We focus on these four isomers because they retain identifiable lone-pair-like SAMOs of the parent superatom (Supplementary Figs. 1–7). Strongly distorted structures in which these orbitals are no longer identifiable are excluded from the comparison with water (Supplementary Fig. 8). Despite their common closed-shell configuration, the four isomers exhibit permanent dipole moments spanning an order of magnitude, from 0.19 to 1.89 D. Among them, isomer 1 most closely resembles water, with two equivalent terminal Al–H bonds and $C_{2v}$ symmetry. Although its H–Mg–H angle ($75.1^\circ$) is considerably smaller than the H–O–H angle in water ($104.5^\circ$), the two molecules have comparable dipole magnitudes (Supplementary Table 1). Yet their dipoles point in opposite directions along their respective angle bisectors, toward the hydrogens in water and away from them in isomer 1.

The reversal of polarity in isomer 1 is consistent with the lower electronegativity of $Mg@Al_{12}$ relative to hydrogen [25]. However, natural population analysis (NPA) [26] assigns negative charges of −0.29 to −0.39 e to hydrogen across all four isomers (Supplementary Tables 2 and 3), despite substantial differences in their electrostatic potential (ESP) distributions and dipole orientations (Fig. 1b). Atomic dipole moment corrected Hirshfeld (ADCH) charges [27], which incorporate atomic polarization into effective point charges, are considerably smaller and even become slightly positive on hydrogen in isomer 4 (Supplementary Table 4). The common hydridic character of hydrogen therefore leaves the diversity of molecular polarities unexplained.

To identify the origin of this diversity without coordinate-origin ambiguity, we apply an origin-independent three-fragment ($Mg@Al_{12}$ + H + H) decomposition based on Hirshfeld partitioning [28] to resolve the molecular dipole into interfragment charge separation ($\mu_{cs}$) and intrafragment polarization ($\mu_{pol}$). In water, charge separation (+0.83 D) and polarization (+1.05 D) reinforce each other along the H–O–H bisector. In all four superatomic analogues, however, these contributions oppose each other along the axis from Mg to the H–H midpoint, with charge separation contributing negatively and polarization positively (Fig. 1b and Supplementary Tables 5 and 6). Charge redistribution within the $Mg@Al_{12}$ superatom accounts for 55–95% (Fig. 1b and Supplementary Tables 7 and 8) of the axial polarization contribution. The balance between these opposing contributions determines the axial polarity of each isomer. Charge separation dominates in isomers 1 and 2, yielding dipole moments of 1.89 and 1.32 D, respectively. In isomer 3, the two contributions nearly cancel, leaving a dipole of only 0.19 D. In isomer 4, polarization (3.97 D) outweighs charge separation (3.03 D), restoring a water-like axial polarity (0.95 D). These trends are broadly reproduced across the additional density functionals and basis sets examined (Supplementary Table 9). The substantial polarization contribution is consistent with the high electronic polarizability of $H_2[Mg@Al_{12}]$. The four isomers exhibit a mean isotropic static polarizability of 545.48 a.u., approximately 58 times that of water (9.48 a.u.) and 11.5 times as large on a per-atom basis (Fig. 1c and Supplementary Table 10).

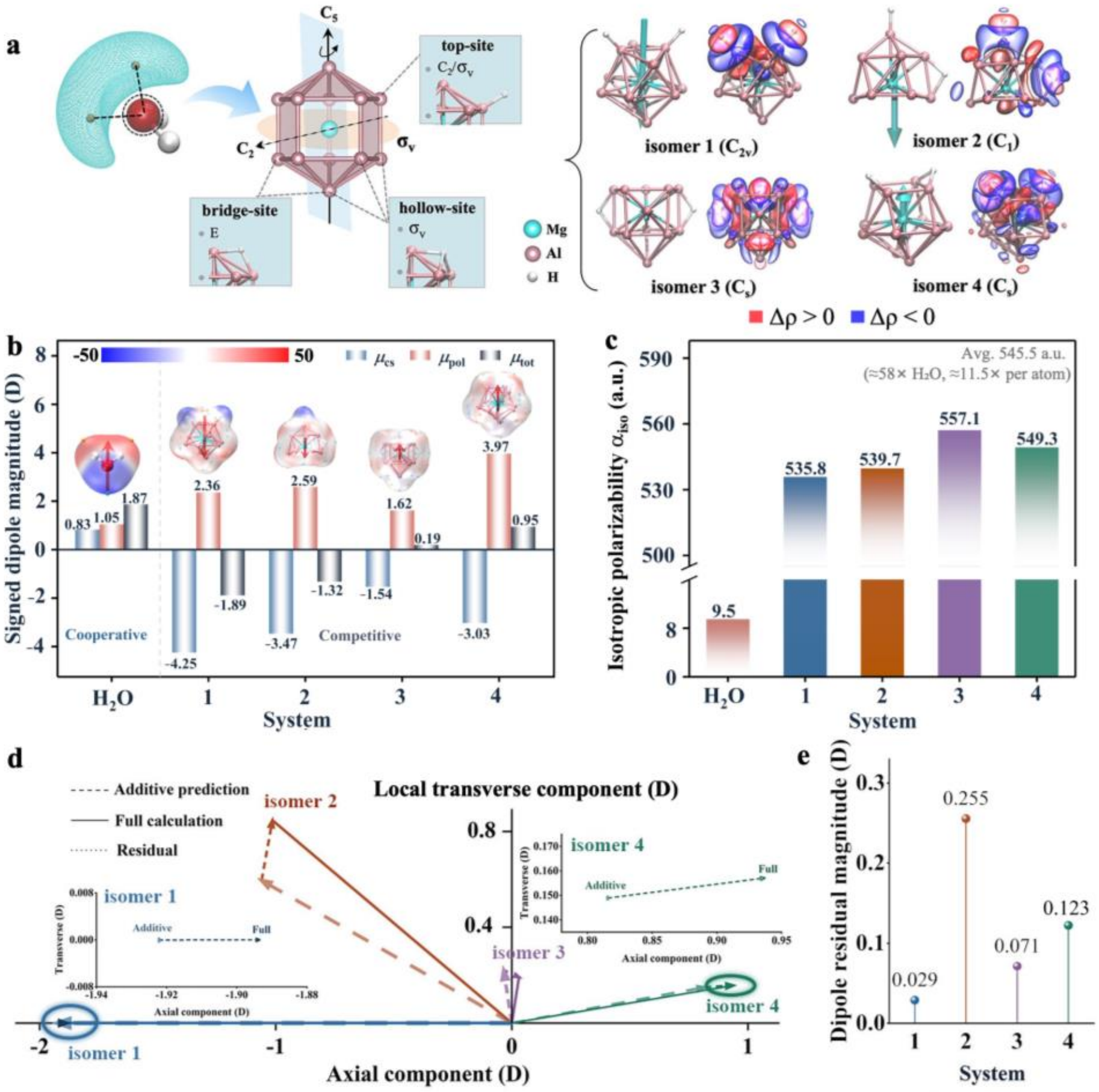

**Fig. 1 | Coordination-dependent dipolar states of $H_2[Mg@Al_{12}]$. a,** Water (cyan, schematic lone-pair density) and symmetry-inequivalent top, bridge and hollow sites on $Mg@Al_{12}$. Right, optimized structures and fragment electron density difference maps of the four isomers, showing electron accumulation (red, +0.001 a.u.) and depletion (blue, −0.001 a.u.). **b,** Charge separation ($\mu_{cs}$) and polarization ($\mu_{pol}$) contributions and their total dipole moment ($\mu_{tot}$). Vector magnitudes are signed according to their projections onto the axis from O or Mg toward the H–H midpoint. The two contributions cooperate in $H_2O$ but compete in all four superatomic isomers. Red arrows indicate total dipole directions on electrostatic potential maps (−50 to +50 kcal $mol^{-1}$). **c,** Isotropic static polarizabilities ($\alpha_{iso}$) of $H_2O$ and the four $H_2[Mg@Al_{12}]$ isomers. The vertical axis is broken to accommodate their different magnitudes. **d,** Additive (dashed) and full (solid) dipole vectors projected onto a plane containing the axis defined in b and each isomer’s full dipole. The additive dipole sums the two monohydride dipoles minus the bare $Mg@Al_{12}$ dipole at fixed dihydride geometry. Dotted arrows denote residuals (full minus additive). Insets magnify vector endpoints for isomers 1 and 4. **e,** Magnitudes of the three-dimensional dipole residuals for the four isomers.

In water, the molecular dipole can be described in terms of the vector sum of two equivalent O–H bond dipoles. How far does this familiar additive picture extend when oxygen is replaced by a superatom? In $H_2[Mg@Al_{12}]$, both hydrogens perturb the same delocalized electron shell, allowing coordination at one site to influence the electronic response at the other. To test the extent of dipole additivity, we calculate the dipole change induced by each hydrogen separately at the fixed geometry of each dihydride. Each single-site response incorporates both local bond formation and electron redistribution throughout the superatom. Adding these responses to the dipole of the bare $Mg@Al_{12}$ superatom frozen at the corresponding dihydride geometry defines an additive reference (Fig. 1d). The difference between the full and additive dipoles quantifies the non-additive response associated with the simultaneous occupation of both sites (Fig. 1e and Supplementary Tables 11 and 12). Despite the spatial extent of the superatomic valence shell, the additive reference reproduces the ordering of dipole magnitudes ($1 > 2 > 4 > 3$) and the axial polarity of three of the four isomers. In isomer 1, both terminal hydrogens reinforce the negative axial dipole of the frozen superatom, accounting for the polarity reversal relative to water. In isomer 4, both bridging hydrogens reinforce its positive axial dipole, which the non-additive response further enhances by 0.123 D.

The limits of this additive picture emerge in isomers 2 and 3. Isomer 2 exhibits the largest non-additive response (0.255 D), which is predominantly transverse (0.251 D) and rotates the dipole by $10.5^\circ$ without changing its axial polarity. In isomer 3, each bridging hydrogen contributes +0.216 D along the reference axis. Together, these contributions nearly compensate the negative axial dipole of the frozen superatom (−0.467 D), leaving an additive projection of −0.035 D. A smaller non-additive response (0.071 D), with an axial component of +0.065 D, is then sufficient to reverse the axial projection to +0.030 D. The contrast between isomers 3 and 4 illustrates how the arrangement of bridging hydrogens determines whether their individual responses reinforce or compensate the dipole of the frozen superatom. The familiar additive picture of water thus extends to a superatomic analogue in which each hydrogen can polarize an entire delocalized shell. Hydrogen coordination controls molecular polarity through the interplay between the dipole of the frozen superatom and the individual site responses. Near cancellation, even a weak non-additive response can determine the axial polarity.

## Superatomic valence shell and lone-pair-like SAMOs

The coordination-dependent dipolar states of $H_2[Mg@Al_{12}]$ prompt a closer examination of the electronic structure of the underlying $Mg@Al_{12}$ superatom. As shown in Fig. 2a, optimized neutral $Mg@Al_{12}$ adopts a slightly prolate $D_{5h}$ geometry (Mg–Al bond lengths of 2.760 and 2.756 Å), whereas two-electron reduction contracts these bonds to 2.722 Å in the nearly icosahedral closed-shell dianion $Mg@Al_{12}^{2-}$ (Fig. 2b). In neutral triplet $Mg@Al_{12}$, the $D_{5h}$ ligand field separates the axial $2P_z$ state from the in-plane $2P_x$ and $2P_y$ states. The axial $2P_z$ orbital is the only doubly occupied SAMO of this frontier 2P shell, serving as a delocalized superatomic functional counterpart to the polarizable oxygen lone pair. Orbital-resolved dipole-coupling analysis reveals direction-dependent coupling between the occupied $2P_z$ SAMO and 15 selected unoccupied orbitals in the same spin channel (Supplementary Table 13). Within this orbital set, the inverse-energy-gap-weighted coupling indices along x and y are nearly identical, consistent with $D_{5h}$ symmetry, whereas the corresponding index along z is approximately 1.75 times as large (Supplementary Table 14 and Supplementary Fig. 9). This anisotropy suggests that the lone-pair-like $2P_z$ SAMO contributes preferentially to polarization along the fivefold axis of the $Mg@Al_{12}$ superatom.

We next examine the basis-function composition and spatial density distribution of the axial $2P_z$-derived SAMO. Although squared coefficient population analysis (SCPA) [29] attributes a dominant weight to Mg-centered $p_z$ basis functions, real-space Hirshfeld partitioning places most of the orbital density on the $Al_{12}$ cage, confirming radial delocalization across the superatom. Consistent with this spatial delocalization, coordination-induced changes in orbital dipole moments across all four $H_2[Mg@Al_{12}]$ isomers extend well beyond the frontier SAMOs (Supplementary Fig. 10), supporting collective polarization of the superatomic valence shell. The density of states (DOS) profiles in Fig. 2c,d further reveal peaks assigned to the frontier $2P_z$-derived and lower-lying $1D_{xz}$-derived SAMOs in both $Mg@Al_{12}$ and $Mg@Al_{12}^{2-}$. Meanwhile, two-dimensional ESP maps and a hydrogen-rotation scan show that preferred coordination sectors coincide with positive ESP extrema and regions of appreciable $2P_z$ amplitude (Fig. 2e,f), pointing to a local role for the $2P_z$-derived SAMO in hydrogen coordination. Together with the orbital-dipole shifts extending beyond the frontier SAMOs, these results show that hydrogen binding engages the $2P_z$-derived SAMO locally while polarizing the broader superatomic valence shell.

Extended transition state-natural orbitals for chemical valence (ETS-NOCV) [30] and electron localization function (ELF) [31] analyses further characterize bonding in isomer 1. The two dominant

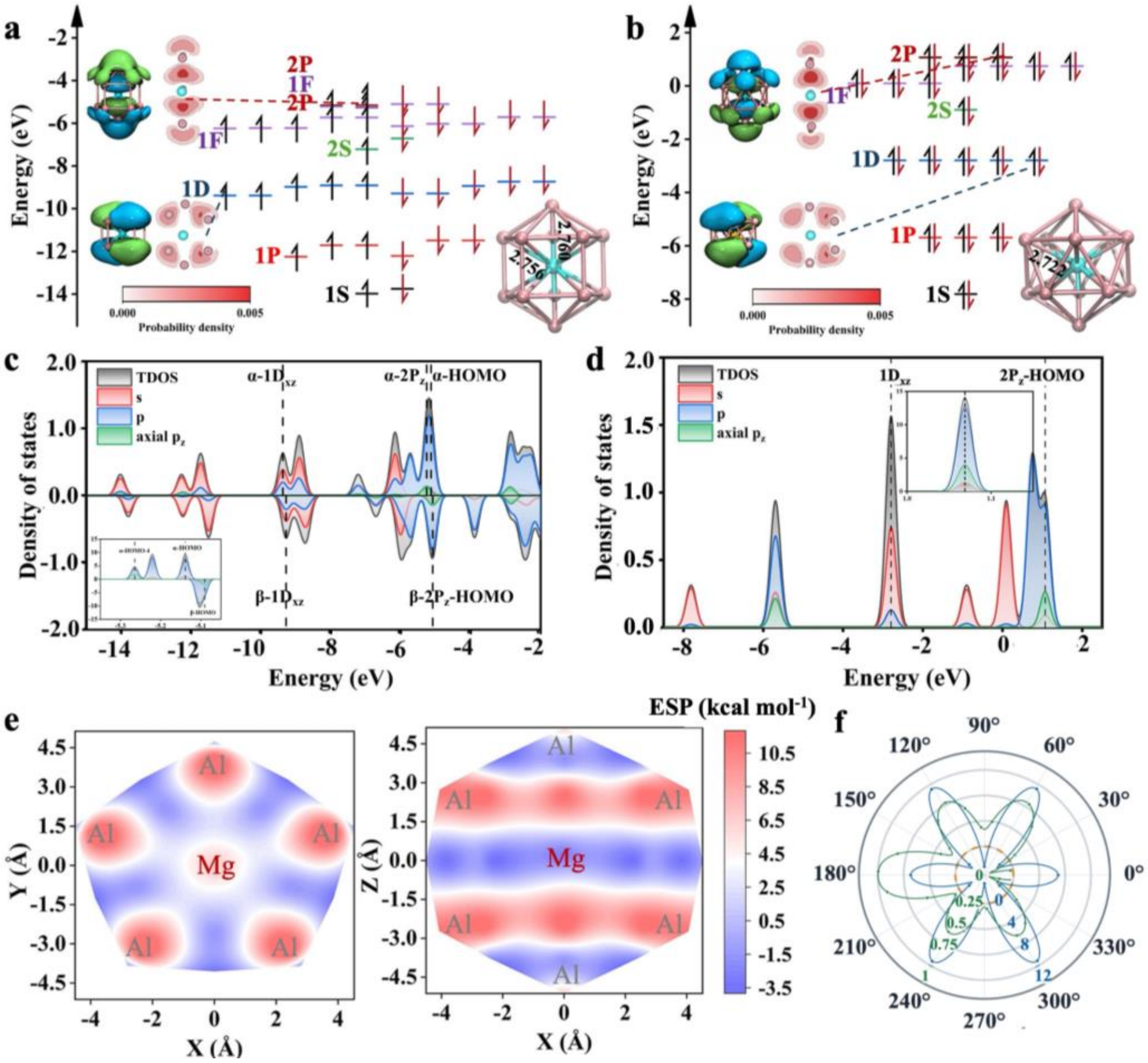

**Fig. 2 | Electronic structures and surface electrostatic properties of $Mg@Al_{12}$ and $Mg@Al_{12}^{2-}$. a,b,** Molecular orbital diagrams, selected lone-pair-like SAMOs and optimized structures of $Mg@Al_{12}$ and $Mg@Al_{12}^{2-}$. **c,d,** Corresponding total and projected DOS. The DOS profiles were calculated using FWHM of 0.30 and 0.02 eV. The broader profile shows the overall orbital splitting, and the narrower profile resolves features near the HOMO. **e,** Two-dimensional ESP maps of $Mg@Al_{12}$ in the equatorial xy and axial xz planes. **f,** Angular distribution of the surface ESP extrema of bare $Mg@Al_{12}$ (blue) and the inverted, normalized energy profile obtained by rotating the second H atom around the fixed cage with the first H atom held in place (green). Blue circles denote angularly averaged ESP extrema. Blue and green radial labels indicate the ESP (kcal $mol^{-1}$) and the dimensionless energy score, respectively.

NOCV pairs indicate $\sigma$ bonding between the in-plane 2P-derived SAMOs and H 1s orbitals, consistent with a predominantly nonbonding axial $2P_z$-derived SAMO. Together with the ELF features of covalent Al–H bonds, these results support a qualitative analogy to the bonding pattern of water (Supplementary Tables 15–18 and Supplementary Figs. 11–13).

## Orbital inheritance and energetic balance

Building on these bonding analyses, we align the $Mg@Al_{12}$ geometries, project the SAMOs onto their parent counterparts, and analyze their basis-function composition. This shows how the lone-pair-like SAMOs respond to coordination and whether they survive it (Fig. 3a–f). Relative to the neutral triplet $Mg@Al_{12}$, the dianion $Mg@Al_{12}^{2-}$ retains a spin-averaged projection weight of 90.63% for the parent $\alpha$-$2P_z$ and $\beta$-$2P_z$ SAMOs. Among the isomers, isomer 2 exhibits the lowest $2P_z$ projection weight at 33.31%, consistent with the inequivalent mixed top-bridge environment. In contrast, isomer 4, in which the two hydrogen atoms occupy equivalent bridge sites, retains greater $2P_z$ character but undergoes a pronounced redistribution of basis-function contributions from the central Mg atom toward two specific Al sites. The projection weight of the $1D_{xz}$-derived SAMO also varies with coordination geometry, reaching a maximum of 75.20% in isomer 4. Together, orbital shapes, compositions and projection weights confirm that both lone-pair-like SAMOs remain identifiable across all four isomers despite coordination-induced mixing.

Coordination preferences also reflect competition between hydrogen-superatom stabilization and cage deformation. Energy decomposition analysis (EDA) [32] reveals that isomer 3 has the strongest interaction energy ($-149.57$ kcal $mol^{-1}$; Fig. 3g) but incurs a prohibitive deformation penalty. Isomer 2 achieves the optimal balance between these competing contributions, giving it the lowest electronic energy among the four isomers, 6.74 kcal $mol^{-1}$ below that of the water-like isomer 1 (Fig. 3h and Supplementary Table 19). Zero-point-corrected CCSD(T) calculations confirm this stability ordering, placing the remaining isomers 7.44–17.77 kcal $mol^{-1}$ higher (Supplementary Table 20). Given that water-like isomer 1 is energetically less favorable, we next examined the pathway connecting isomers 1 and 2 (Fig. 3i). At the same DFT level used for Fig. 3h, the conversion proceeds via hydrogen migration and subsequent cage rearrangement, with electronic energy barriers of 5.18 and 0.59 kcal $mol^{-1}$ relative to their preceding minima. Because the intermediate formed by hydrogen migration (isomer 2′) remains 1.25 kcal $mol^{-1}$ above isomer 1, the net stabilization ($-6.74$ kcal mol$^{-1}$) arises from cage rearrangement, while the finite initial barrier confirms that isomer 1 is a genuine metastable minimum whose relaxation to isomer 2 remains thermally accessible (Supplementary Fig. 14).

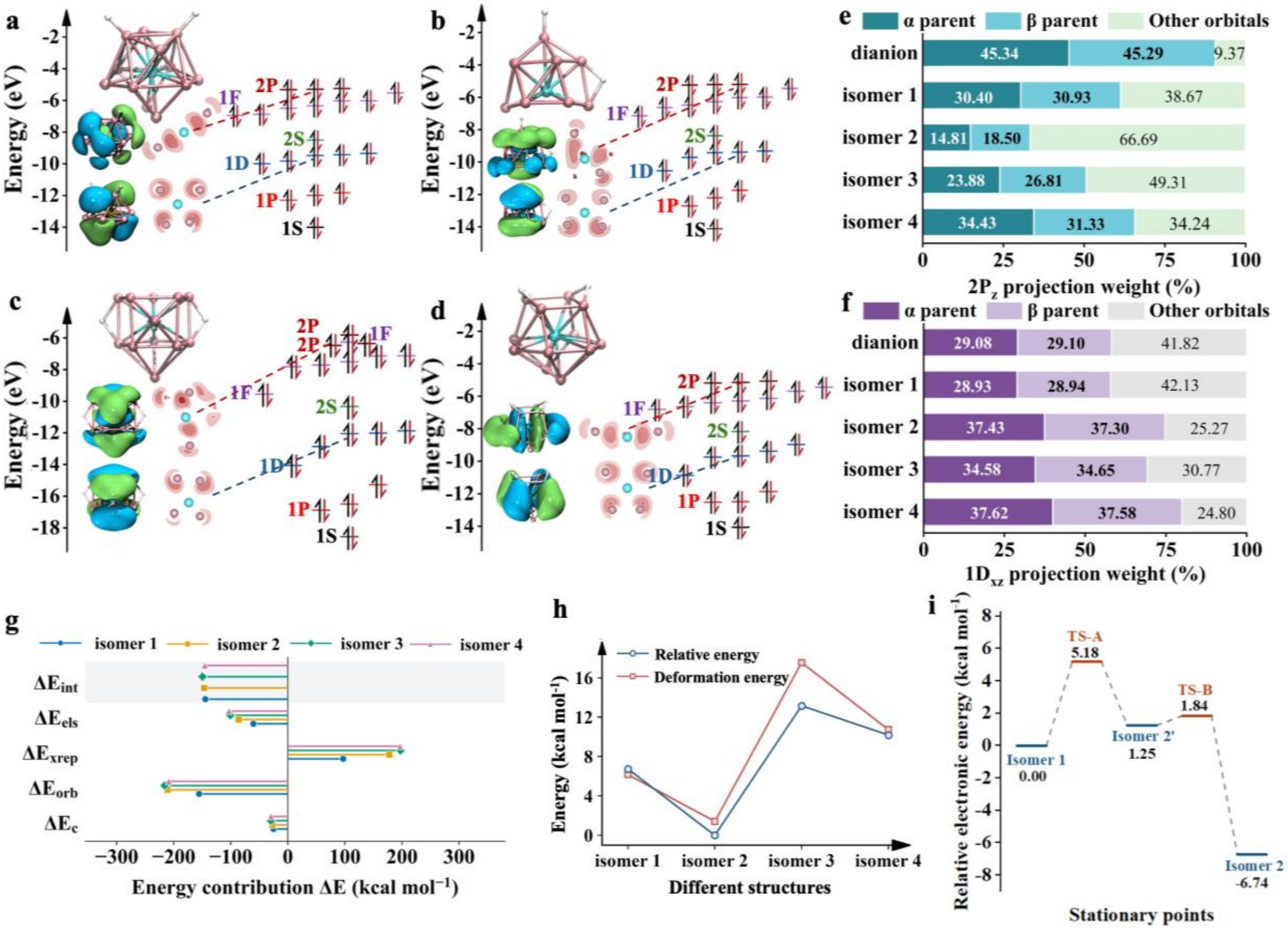

**Fig. 3 | Coordination-dependent orbital inheritance and interaction energetics in $H_2[Mg@Al_{12}]$. a–d,** Orbital diagrams for isomers 1–4, showing the selected $2P_z$-derived and $1D_{xz}$-derived SAMOs. **e,f,** Spin-averaged normalized projection weights for the parent $2P_z$-derived and $1D_{xz}$-derived SAMOs of neutral triplet $Mg@Al_{12}$. Each spin segment shows half the normalized weight for that channel. The remaining segment (100% minus their sum) denotes the contribution from other orbitals. **g,** EDA of the four isomers, showing the total interaction energy ($\Delta E_{int}$) and its electrostatic ($\Delta E_{els}$), exchange-repulsion ($\Delta E_{xrep}$), orbital ($\Delta E_{orb}$) and combined correlation ($\Delta E_c$) contributions. **h,** Relative electronic energies (referenced to isomer 2) and cage deformation energies (referenced to the independently optimized bare parent $Mg@Al_{12}$). **i,** Two-step isomerization pathway from isomer 1 to isomer 2 via intermediate isomer 2′ and transition states TS-A and TS-B, with relative electronic energies referenced to isomer 1. All energies in g–i are given in kcal $mol^{-1}$.

## Vibrational and electronic spectroscopic signatures

The distinct coordination geometries and electronic structures of the four isomers are also reflected in their calculated spectra. As shown in Fig. 4a–d, the characteristic Al–H stretching bands shift substantially with hydrogen coordination. Isomer 1 shows prominent infrared (IR) and Raman bands near 1,895 cm$^{-1}$, whereas those of isomer 3 occur at 1,139 cm$^{-1}$ and 1,153 cm$^{-1}$, respectively. This pronounced shift to lower wavenumbers is consistent with the three-center Al–H–Al bonding associated with bridge-coordinated hydrogen. Additional low-frequency bands involve collective cage breathing modes, which have no counterpart in isolated $H_2O$. Time-dependent density functional theory predicts absorption maxima between 326 nm and 373 nm across the four isomers, placing these bands in the near-ultraviolet region. Analysis of natural transition orbitals (NTOs) [33] confirms that these excitations involve substantial participation from the delocalized cage. This optical response suggests an intrinsic link between the coordination-dependent polarizability and the accessible electronic transitions. Hydrogen coordination therefore shifts both the Al–H stretching bands and the electronic excitations of the $Al_{12}$ cage. Together, these complementary spectroscopic signatures provide a potential experimental means of distinguishing the coordination isomers and identifying the structural origins of their distinct dipolar states.

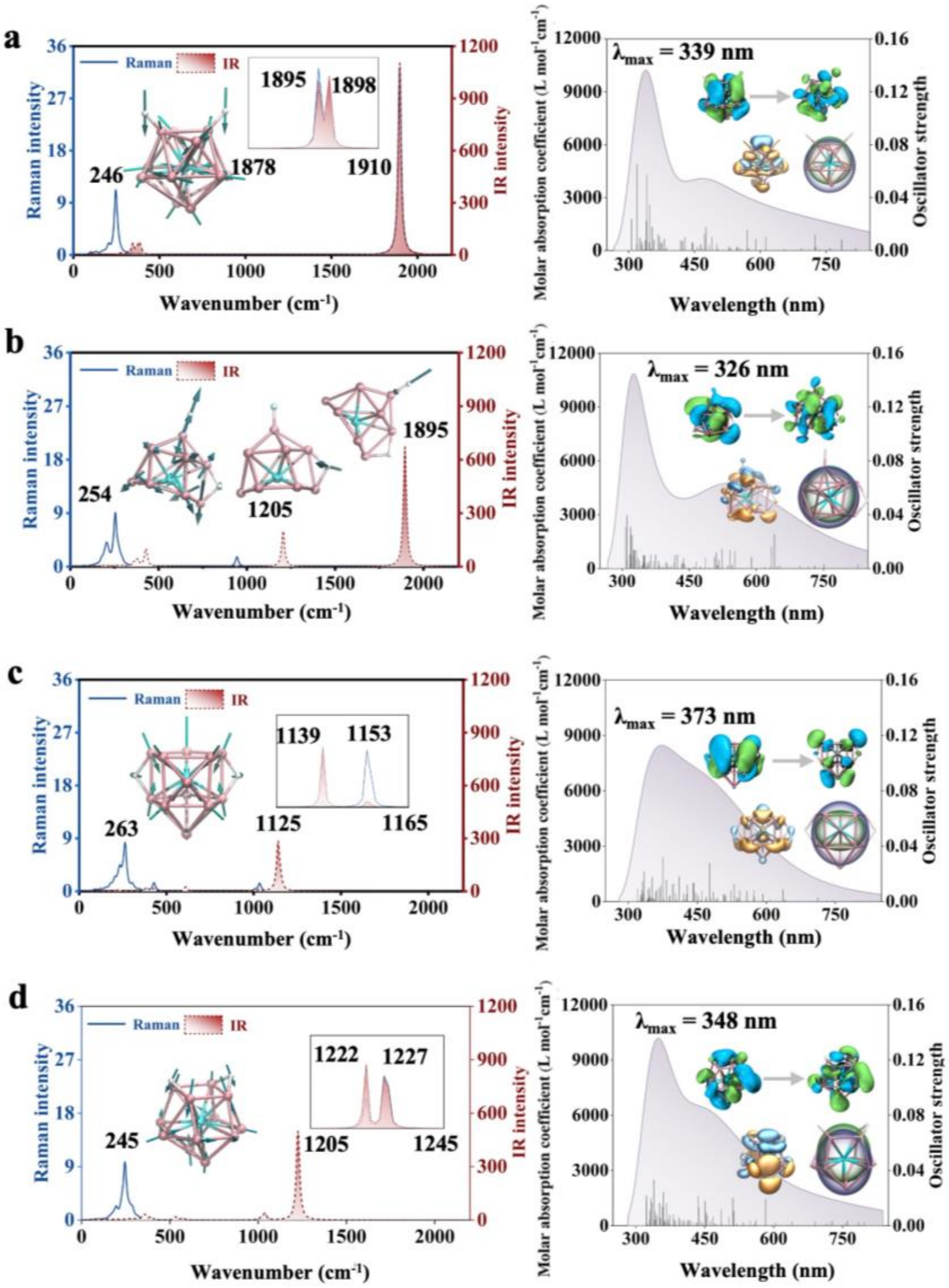

**Fig. 4 | Calculated vibrational and electronic spectra of isomers 1–4. a–d,** Rows correspond to isomers 1–4, from top to bottom. Left panels show Raman (blue, left axis) and IR (red, right axis) spectra. Structural illustrations depict selected normal modes, with arrows indicating atomic displacements. Right panels show simulated UV-vis absorption spectra (shaded curves, left axis) and oscillator strengths of individual vertical excitations (sticks, right axis). Absorption maxima ($\lambda_{max}$) are labeled. Insets show representative hole and electron NTOs, from left to right, for selected excitations contributing to the principal absorption bands, together with the corresponding hole and electron density distributions and their smoothed representations. The two colors within each NTO indicate opposite orbital phases. Electron and hole densities are shown in blue and orange, respectively; their smoothed distributions are shown in green and purple, respectively.

## Inter-unit association, IR shifts and dimer dipoles

To examine how hydrogen coordination governs dimer assembly and polarity, we constructed initial dimers from isomers 1 and 4, which retain high projection weights of the parent $2P_z$-derived

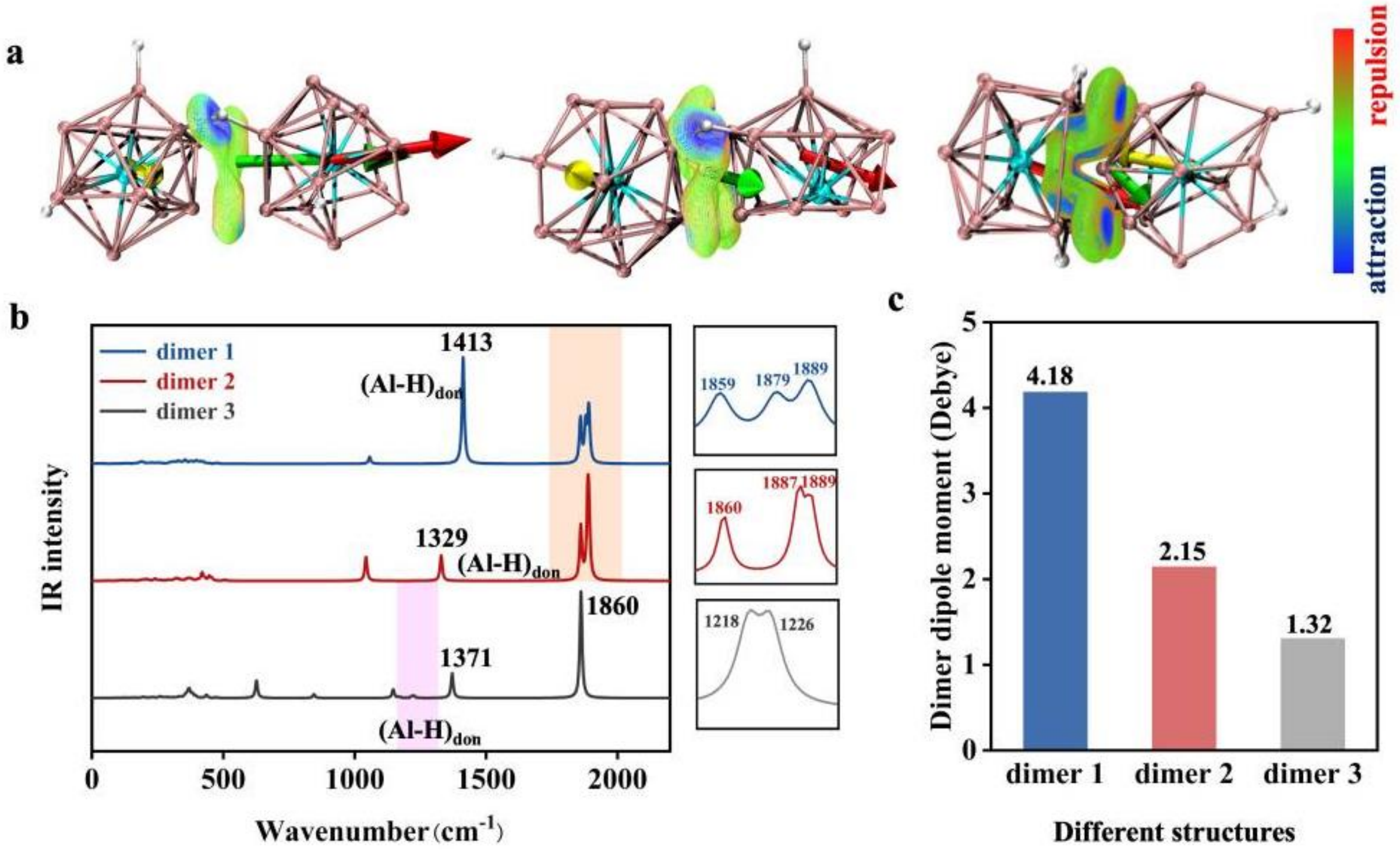

**Fig. 5 | Inter-unit interactions, IR spectra and dipole moments of the three $(H_2[Mg@Al_{12}])_2$ dimers. a,** Optimized structures of dimers 1–3, from left to right, overlaid with IGMH $\delta g^{inter}$ isosurfaces at 0.05 a.u., colored according to $\text{sign}(\lambda_2)\rho$ calculated from the electron density. Blue and red indicate negative and positive values, with green corresponding to values near zero. Red and yellow arrows indicate the Hirshfeld fragment dipole contributions of the two monomer units in each dimer. Green arrows indicate the directions of the total dimer dipole moments. **b,** Calculated IR spectra of dimer 1 (blue), dimer 2 (red) and dimer 3 (grey). The three insets on the right show magnified views of the corresponding shaded regions in the main panel. **c,** Calculated dipole moments of the three dimers.

SAMO. Geometry optimization yields three representative configurations of $(H_2[Mg@Al_{12}])_2$ (Fig. 5a) whose monomers remain intact while linking through inter-unit Al–Al and Al–H contacts, consistent with previous studies showing that closed-shell superatoms assemble via inter-unit bonds while preserving monomer structural integrity [17,22]. Independent gradient model based on Hirshfeld partition (IGMH) [34] and Mayer bond order [35] analyses indicate pronounced interfacial bonding, with shortest inter-unit Al–Al bond orders (0.74–0.89 at 2.53–2.59 Å) matching intra-unit values (0.56–0.85; Supplementary Tables 21–23). Electron density topology [36] further distinguishes two linkage motifs (Supplementary Fig. 15 and Supplementary Table 24). Dimers 1 and 2 form inter-unit Al–H–Al bridges with Al–H bond critical point (BCP) densities of 0.047–0.054 a.u., approximately twice the H···O BCP density in $(H_2O)_2$ (0.026 a.u.). In contrast, dimer 3 retains intra-unit bridging hydrogens alongside an interfacial H···superatom contact. Direct inter-unit Al–Al bond paths also appear in dimers 2 and 3, with BCP densities of 0.036–0.044 and 0.033–0.035 a.u., respectively, both within the corresponding intra-unit ranges.

Counterpoise-corrected binding energies quantify the strength of these interfacial contacts, reaching 64.19, 97.58 and 102.16 kcal $mol^{-1}$ for dimers 1–3 (Supplementary Table 25), far above the 5.22 kcal $mol^{-1}$ of $(H_2O)_2$ at the same level, with 29.4–44.5% of the interaction energy offset by monomer deformation. Energy decomposition identifies orbital stabilization as the largest attractive term (−240.9, −373.4 and −474.2 kcal $mol^{-1}$, respectively; Supplementary Table 26), helping explain their stronger binding relative to the hydrogen-bonded water dimer.

Despite this strong association, calculated IR spectra retain diagnostic Al–H stretching bands that resolve interfacial coordination (Fig. 5b). Non-interfacial terminal Al–H stretches remain near 1,860–1,890 $cm^{-1}$, whereas interfacial Al–H modes redshift markedly. In dimers 1 and 2, donor Al–H stretches of the inter-unit Al–H–Al bridges appear at 1,413 and 1,329 $cm^{-1}$ (redshifted by 466 and 531 $cm^{-1}$ relative to terminal Al–H stretches on the same cage), reflecting bond elongation upon bridging. In dimer 3, coupled stretches of the interface-facing intra-unit bridges (1,218 and 1,226 $cm^{-1}$) lie 153 and 145 $cm^{-1}$ below the non-interfacial bridge mode (1,371 $cm^{-1}$). Although the donor redshifts in dimers 1 and 2 resemble O–H···O hydrogen-bond shifts in $(H_2O)_2$, they stem from much stronger Al–H–Al bridging and inter-unit Al–Al bonding.

As shown in Fig. 5c, the three dimer configurations have distinct net dipole moments of 4.18, 2.15 and 1.32 D for dimers 1, 2 and 3, respectively, shown in Fig. 5a as green vectors summing the two Hirshfeld monomer contributions from the full dimer density. Subtracting the vector sum of the two isolated neutral monomers frozen at their dimer geometries and orientations isolates the association-induced electronic response [37] (Supplementary Fig. 16 and Supplementary Tables 27–30). Relative to this frozen-monomer reference, binding enhances the dipole in dimers 1 and 3, attenuates it in dimer 2, and rotates the net vector by $22.5^{\circ}$, $52.7^{\circ}$ and $53.8^{\circ}$, respectively. Monomer alignment thus sets only a baseline, and interfacial electronic redistribution can substantially reorient and reshape assembly polarity.

## Conclusion

In summary, replacing oxygen in water with the $Mg@Al_{12}$ superatom reveals both the reach and the limits of an atom-centered description of molecular polarity. Although all four closed-shell coordination isomers of $H_2[Mg@Al_{12}]$ retain identifiable lone-pair-like orbital character, their permanent dipole moments range from 0.19 to 1.89 D. The dipole of the $C_{2v}$ isomer nearly matches that of water in magnitude but points in the opposite direction along the corresponding angle bisector. These contrasting dipolar states reflect coordination-dependent competition between hydrogen-induced charge separation and collective polarization of the superatomic valence shell. A fixed-geometry additive reference constructed from single-site responses reproduces the ordering of dipole magnitudes and the inverted polarity of isomer 1. In isomer 3, however, near cancellation of the additive axial contributions allows even a small non-additive response to reverse the axial sign. The limits of dipole additivity also emerge upon dimerization. Direct inter-unit Al–Al contacts and Al–H–Al bridges give rise to binding energies more than an order of magnitude greater than in the water dimer. Electronic redistribution upon association reorients the net dipole by up to $54^\circ$ relative to the vector sum of the frozen monomer dipoles. The predicted redshifts of donor Al–H stretches, together with coordination-dependent monomer vibrational and near-ultraviolet absorption bands, provide spectroscopic signatures for distinguishing these species.

Substituting a superatom for a p-block atom therefore does more than reproduce a frontier configuration. It enables local coordination to reshape molecular polarity through collective shell polarization at fixed composition. $H_2[Mg@Al_{12}]$ provides a mechanistic prototype for extending this substitution strategy to a broader family of water analogues. The chemical diversity of superatoms offers scope for selecting oxygen-like centers with different electronegativities, shell sizes and polarizabilities, potentially enabling both quantitative tuning of dipole magnitudes and qualitative reversal of polarity.

# Methods

All calculations were performed using Gaussian 16 [38]. Geometry optimizations, harmonic vibrational frequency analyses, and static dipole polarizability tensor evaluations were carried out using the B3LYP functional [39,40] with Grimme’s D3 dispersion correction [41] and Becke–Johnson damping [42], paired with the aug-cc-pVDZ basis set [43,44]. Permanent dipole moments and single-point electronic energies were refined at the B3LYP-D3(BJ)/def2-TZVPD [45,46] and B3LYP-D3(BJ)/def2-TZVPP [45] levels, respectively. To benchmark method sensitivity for the four hydrogen-coordination isomers, dipole moments were additionally evaluated using two other density functionals, and relative electronic energies were validated via CCSD(T)/aug-cc-pVTZ [43,47] single-point calculations combined with zero-point energy (ZPE) corrections from the B3LYP-D3(BJ)/aug-cc-pVDZ frequency analyses. Along the isomerization pathway connecting isomers 1 and 2, stationary points (TS-A, intermediate isomer 2′ and TS-B) were located, verified by harmonic frequency analyses (one imaginary frequency per transition state; none for minima) and linked by bidirectional intrinsic reaction coordinate (IRC) calculations at the geometry optimization level. Relative electronic energies in Fig. 3i were obtained at the single-point electronic-energy level defined above. Dimer binding energies were corrected for basis-set superposition error (BSSE) [48] using the counterpoise method at the B3LYP-D3(BJ)/def2-TZVPP [45] level. Energy decomposition analysis (sobEDA) [32] was performed at the same level for both monomers and dimers, partitioning interaction energies into electrostatic, exchange-repulsion, orbital, and combined correlation (DFT correlation plus dispersion) terms. Deformation energies were defined as the electronic energy difference between the unrelaxed bare $Mg@Al_{12}$ superatom extracted from each optimized hydrogenated structure and the independently optimized bare $Mg@Al_{12}$, evaluated at the same level of theory with identical charge and spin multiplicity (fragment definitions and electronic reference states are detailed in the Supplementary Information, SI). For each dimer, the association-induced dipole was obtained by subtracting the vector sum of the two isolated neutral monomer dipoles from the total dimer dipole, with all vectors evaluated in the common dimer geometry and coordinate frame. Wavefunction and bonding analyses were conducted using Multiwfn [49], including electrostatic potential (ESP) and fragment electron density difference mapping, origin-independent three-fragment dipole decomposition, electron localization function (ELF) [31], natural transition orbital (NTO) [33], independent gradient model based on Hirshfeld partition (IGMH) [34], and extended transition state-natural orbitals for chemical valence (ETS-NOCV) [30] analyses. Orbital projection weights were obtained by separately normalizing the squared overlaps of each selected target orbital with the $\alpha$-spin and $\beta$-spin reference orbitals of neutral triplet $Mg@Al_{12}$. The resulting normalized projection weights were then averaged with equal weights over the two spin channels, as detailed in the SI. Electron-density topology was analyzed within the quantum theory of atoms in molecules (QTAIM) at a consistent level of theory for both the superatomic dimers and the water dimer. Infrared and Raman spectra were simulated using Lorentzian broadening with a full width at half maximum (FWHM) of 20 $cm^{-1}$ (and 1 $cm^{-1}$ in expanded views to resolve closely spaced modes). Time-dependent DFT (TD-DFT) [50] calculations at the geometry optimization level were performed for the lowest 100 excited states to obtain vertical excitation energies and oscillator strengths. Electronic absorption spectra were generated using Gaussian broadening with a FWHM of 0.667 eV. Additional computational details, BSSE [48] values and Cartesian coordinates of all optimized structures (Supplementary Tables 31–42) are provided in the SI.

## References

1. Clough, S.A., Beers, Y., Klein, G.P. & Rothman, L.S. Dipole moment of water from Stark measurements of $H_2O$, HDO, and $D_2O$. *J. Chem. Phys.* **59**, 2254-2259 (1973).
2. Eisenberg, D. & Kauzmann, W. *The Structure and Properties of Water* (Oxford University Press, 2005)
3. Luzar, A. & Chandler, D. Hydrogen-bond kinetics in liquid water. *Nature* **379**, 55-57 (1996).
4. Cowan, M.L. et al. Ultrafast memory loss and energy redistribution in the hydrogen bond network of liquid $H_2O$. *Nature* **434**, 199-202 (2005).
5. Brini, E. et al. How Water's Properties Are Encoded in Its Molecular Structure and Energies. *Chem. Rev.* **117**, 12385-12414 (2017).
6. Gregory, J.K., Clary, D.C., Liu, K., Brown, M.G. & Saykally, R.J. The Water Dipole Moment in Water Clusters. *Science* **275**, 814-817 (1997).
7. Bakker, H.J. & Skinner, J.L. Vibrational Spectroscopy as a Probe of Structure and Dynamics in Liquid Water. *Chem. Rev.* **110**, 1498-1517 (2010).
8. Knight, W.D. et al. Electronic Shell Structure and Abundances of Sodium Clusters. *Phys. Rev. Lett.* **52**, 2141-2143 (1984).
9. Reveles, J.U. et al. Designer magnetic superatoms. *Nat. Chem.* **1**, 310-315 (2009).
10. Reber, A.C. & Khanna, S.N. Superatoms: Electronic and Geometric Effects on Reactivity. *Acc. Chem. Res.* **50**, 255-263 (2017).
11. Bergeron, D.E., Castleman, A.W., Jr., Morisato, T. & Khanna, S.N. Formation of $Al_{13}I^-$: evidence for the superhalogen character of $Al_{13}$. *Science* **304**, 84-87 (2004).
12. Jena, P. Beyond the Periodic Table of Elements: The Role of Superatoms. *J. Phys. Chem. Lett.* **4**, 1432-1442 (2013).

13. Doud, E.A. et al. Superatoms in materials science. *Nat. Rev. Mater.* **5**, 371-387 (2020).
14. Koyasu, K., Akutsu, M., Mitsui, M. & Nakajima, A. Selective formation of $MSi_{16}$ (M = Sc, Ti, and V). *J. Am. Chem. Soc.* **127**, 4998-4999 (2005).
15. Saito, R., Isozaki, K., Mizuhata, Y. & Nakamura, M. Synthesis of $N_2$-Type Superatomic Molecules. *J. Am. Chem. Soc.* **146**, 20930-20936 (2024).
16. Reveles, J.U., Khanna, S.N., Roach, P.J. & Castleman, A.W., Jr. Multiple valence superatoms. *Proc. Natl Acad. Sci.* **103**, 18405-18410 (2006).
17. Chiu, T.-H. et al. Homoleptic Platinum/Silver Superatoms Protected by Dithiolates: Linear Assemblies of Two and Three Centered Icosahedra Isolobal to $Ne_2$ and $I_3^-$. *J. Am. Chem. Soc.* **141**, 12957-12961 (2019).
18. Xue, D. et al. Dual-Valence Characteristics of $Be_{11}$: Tin/Lead-like Superatom. *Inorg. Chem.* **63**, 3477-3485 (2024).
19. Xue, D. et al. On Close Parallels between the Zintl-Based Superatom $Ge_9Be$ and Chalcogen Elements. *Inorg. Chem.* **60**, 3196-3206 (2021).
20. Sun, W.M. et al. Quasi-Chalcogen Characteristics of $Al_{12}Be$: A New Member of the Three-Dimensional Periodic Table. *J. Phys. Chem. C* **120**, 2464-2471 (2016).
21. Gong, Z. et al. A stable superatomic nitrogen ring crystal under ambient conditions. *Sci. Adv.* **12**, eaee5798 (2026).
22. Yu, F. et al. Super-defects in superatomic crystals. *Acta Mater.* **275**, 120047 (2024).
23. Yu, F.M., Li, R., Yang, X.R., Shi, Y.L. & Wang, Z.G. Superatomic-based chirality: Asymmetric structures constructed by superatoms. *Aggregate* **5**, e539 (2024).
24. Bista, D., Sengupta, T. & Khanna, S.N. Massive dipoles across the metal-semiconductor cluster interface: towards chemically controlled rectification. *Phys. Chem. Chem. Phys.* **23**, 18975-18982 (2021).
25. Pearson, R.G. Absolute electronegativity and hardness correlated with molecular orbital theory. *Proc. Natl Acad. Sci.* **83**, 8440-8441 (1986).
26. Reed, A.E., Weinstock, R.B. & Weinhold, F. Natural population analysis. *J. Chem. Phys.* **83**, 735-746 (1985).
27. Lu, T. & Chen, F. Atomic dipole moment corrected Hirshfeld population method. *J. Theor. Comput. Chem.* **11**, 163-183 (2012).
28. Hirshfeld, F.L. Bonded-Atom Fragments for Describing Molecular Charge Densities. *Theor. Chim. Acta* **44**, 129-138 (1977).
29. Lu, T. & Chen, F.-W. Calculation of Molecular Orbital Composition. *Acta Chim. Sin.* **69**, 2393-2406 (2011).
30. Mitoraj, M.P., Michalak, A. & Ziegler, T. A Combined Charge and Energy Decomposition Scheme for Bond Analysis. *J. Chem. Theory Comput.* **5**, 962-975 (2009).
31. Becke, A.D. & Edgecombe, K.E. A simple measure of electron localization in atomic and molecular systems. *J. Chem. Phys.* **92**, 5397-5403 (1990).
32. Lu, T. & Chen, Q. Simple, Efficient, and Universal Energy Decomposition Analysis Method Based on Dispersion-Corrected Density Functional Theory. *J. Phys. Chem. A* **127**,

7023-7035 (2023).

33. Martin, R.L. Natural transition orbitals. *J. Chem. Phys.* **118**, 4775-4777 (2003).

34. Lu, T. & Chen, Q. Independent gradient model based on Hirshfeld partition: A new method for visual study of interactions in chemical systems. *J. Comput. Chem.* **43**, 539-555 (2022).

35. Mayer, I. Bond order and valence indices: a personal account. *J. Comput. Chem.* **28**, 204-221 (2007).

36. Bader, R.F.W. *Atoms in Molecules: A Quantum Theory* (Oxford Univ. Press, 1990).

37. Tyrcha, B., Gupta, T., Patkowski, K. & Żuchowski, P.S. Analytical Derivatives of Symmetry-Adapted Perturbation Theory Corrections for Interaction-Induced Properties. *J. Chem. Theory Comput.* **21**, 4562-4578 (2025).

38. Frisch, M.J. et al. *Gaussian 16 Revision C.01* (Gaussian, 2016).

39. Becke, A.D. Density-functional thermochemistry. III. The role of exact exchange. *J. Chem. Phys.* **98**, 5648–5652 (1993).

40. Lee, C., Yang, W. & Parr, R.G. Development of the Colle-Salvetti correlation-energy formula into a functional of the electron density. *Phys. Rev. B* **37**, 785-789 (1988).

41. Grimme, S., Antony, J., Ehrlich, S. & Krieg, H. A consistent and accurate ab initio parametrization of density functional dispersion correction (DFT-D) for the 94 elements H-Pu. *J. Chem. Phys.* **132**, 154104 (2010).

42. Grimme, S., Ehrlich, S. & Goerigk, L. Effect of the Damping Function in Dispersion Corrected Density Functional Theory. *J. Comput. Chem.* **32**, 1456-1465 (2011).

43. Kendall, R.A., Dunning, T.H. & Harrison, R.J. Electron affinities of the first-row atoms revisited. Systematic basis sets and wave functions. *J. Chem. Phys.* **96**, 6796-6806 (1992).

44. Woon, D.E. & Dunning, T.H., Jr. Gaussian basis sets for use in correlated molecular calculations. III. The atoms aluminum through argon. *J. Chem. Phys.* **98**, 1358-1371 (1993).

45. Weigend, F. & Ahlrichs, R. Balanced basis sets of split valence, triple zeta valence and quadruple zeta valence quality for H to Rn: Design and assessment of accuracy. *Phys. Chem. Chem. Phys.* **7**, 3297-3305 (2005).

46. Rappoport, D. & Furche, F. Property-optimized Gaussian basis sets for molecular response calculations. *J. Chem. Phys.* **133**, 134105 (2010).

47. Raghavachari, K., Trucks, G.W., Pople, J.A. & Head-Gordon, M. A fifth-order perturbation comparison of electron correlation theories. *Chem. Phys. Lett.* **157**, 479-483 (1989).

48. Boys, S.F. & Bernardi, F. The calculation of small molecular interactions by the differences of separate total energies. Some procedures with reduced errors. *Mol. Phys.* **19**, 553–566 (1970).

49. Lu, T. & Chen, F. Multiwfn: a multifunctional wavefunction analyzer. *J. Comput. Chem.* **33**, 580-592 (2012).

50. Bauernschmitt, R. & Ahlrichs, R. Treatment of electronic excitations within the adiabatic approximation of time dependent density functional theory. *Chem. Phys. Lett.* **256**, 454-464 (1996).

## Data availability

All data supporting the findings of this study are available within the article and its Supplementary Information. Source data are available from the authors on reasonable request.

## Acknowledgements

This work was supported by the Fundamental and Interdisciplinary Disciplines Breakthrough Plan of the Ministry of Education of China (No. JYB2025XDXM403), the National Key Research and Development Program of China (No. 2024YFA1409900), the Science and Technology Development Program of Jilin Province of China (20250102014JC) and the National Natural Science Foundation of China (grant number 11974136). Z. W. also acknowledges the High-Performance Computing Center of Jilin University and National Supercomputing Center in Shanghai.

## Author contributions

Z. W. initiated and supervised the work. Siyuan Li performed simulations and calculations. S. Li, S. Liu, Z.G., B.L. and Z.W. discussed the results. Siyuan Li and Z. W. prepared the manuscript.

## Competing interests

All authors declare no competing interests.

## Supplementary information

This file provides additional computational procedures and data for charge distributions, polarizabilities, fragment-dipole decompositions and SAMO analyses. It also includes orbital dipole-coupling calculations, ETS-NOCV and electron-localization analyses, interaction-energy and cage-deformation analyses, and angular potential energy scans. Dimer data include frozen-monomer and association-induced dipoles, counterpoise-corrected binding energies, EDA, critical point properties and Mayer bond orders.